\documentclass[10pt]{article}
\usepackage[paperwidth=595.32bp,paperheight=841.92bp,
            left=72bp,right=72bp,top=90bp,bottom=90bp]{geometry}
\usepackage{fontspec}
\ifdefined\XeTeXgenerateactualtext\XeTeXgenerateactualtext=1\relax\fi
\defaultfontfeatures{Kerning=Off}

\newcommand{\systembodyfont}{\setmainfont[Ligatures=NoCommon]{Times New Roman}}
\newcommand{\systemheadingfont}{\setsansfont{Arial}}
\InputIfFileExists{arxiv-fonts.cfg}{}{}
\IfFileExists{fonts/times.ttf}
  {\setmainfont[Path=fonts/,BoldFont=timesbd.ttf,ItalicFont=timesi.ttf,
                Ligatures=NoCommon]{times.ttf}}
  {\systembodyfont}
\IfFileExists{fonts/arialbd.ttf}
  {\setsansfont[Path=fonts/,BoldFont=arialbd.ttf]{arialbd.ttf}}
  {\systemheadingfont}
\usepackage[hidelinks,unicode]{hyperref}

\title{Quantum Computational Thinking: A Conceptual Exploration}
\author{Raquel Coelho \and Raja Krishnaswamy \and Ibrahim Oluwajoba Adisa \and Junyu Liu}
\date{}
\hypersetup{pdftitle={Quantum Computational Thinking: A Conceptual Exploration},
  pdfauthor={Raquel Coelho, Raja Krishnaswamy, Ibrahim Oluwajoba Adisa, Junyu Liu}}

\newcommand{\wrap}{\linebreak}
\newcommand{\originalpage}{\newpage}
\newcommand{\bodyfont}{\fontsize{9.96bp}{11.5bp}\selectfont}
\makeatletter
\newcommand{\papertitle}{%
  \begingroup\centering\sffamily\bfseries\fontsize{14.04bp}{16bp}\selectfont
  \noindent\rule{0pt}{13.08bp}\@title\par\endgroup}
\makeatother
\newcommand{\authorblock}[4]{%
  \begingroup\centering
  \baselineskip=28.44bp \noindent #1\par
  \baselineskip=12.48bp #2\par
  \baselineskip=11.40bp #3\par
  \baselineskip=11.52bp #4\par
  \endgroup}
\newenvironment{paperabstract}
  {\par\begingroup\advance\leftskip by 36bp\advance\rightskip by 36bp
   \vskip11.54bp\noindent\textbf{Abstract:} \ignorespaces}
  {\par\endgroup}
\newcommand{\papersection}[2][0bp]{%
  \par\addpenalty{-300}\vskip\dimexpr13.88bp+#1\relax
  \begingroup\sffamily\bfseries\fontsize{12bp}{11.5bp}\selectfont
  \lineskiplimit=-100pt
  \noindent\rule{0pt}{11.28bp}#2\par\endgroup
  \nobreak\vskip0.38bp\noindent\ignorespaces}
\newcommand{\reference}{\par\hangindent=36bp\hangafter=1\noindent\ignorespaces}
\newcommand{\indentedreference}{\par\hangindent=36bp\hangafter=0\noindent\ignorespaces}

\begin{document}
\bodyfont
\papertitle
\authorblock
  {Raquel Coelho, University of Pittsburgh, \href{mailto:r.coelho@pitt.edu}{r.coelho@pitt.edu}}
  {Raja Krishnaswamy, University of Pittsburgh, \href{mailto:rek94@pitt.edu}{rek94@pitt.edu}}
  {Ibrahim Oluwajoba Adisa, Stanford University, \href{mailto:jobaa@stanford.edu}{jobaa@stanford.edu}}
  {Junyu Liu, University of Pittsburgh, \href{mailto:junyuliu@pitt.edu}{junyuliu@pitt.edu}}

\begin{paperabstract}
Computational Thinking (CT) frameworks have expanded over the past two decades
to address technological advances and sociotechnical concerns, yet they remain grounded in\wrap{}
classical, deterministic computational logic. Quantum information science introduces
fundamentally different principles for representing and processing information, requiring
learners to engage with non-intuitive, probabilistic, and relational forms of reasoning that depart
from classical computational models. Drawing on frameworks by Brennan and Resnick and
Kafai et al., we explore what Quantum Computational Thinking (QCT) might entail and open a\wrap{}
dialogue about how the learning sciences community might prepare learners for a quantum-%
mediated world, with attention to access, democratic participation, and the challenges of
developing new intuitions.
\end{paperabstract}

\papersection{Introduction}
Definitions of Computational Thinking (CT) and its associated competencies have evolved in response to
advances in computing and the growing sociotechnical impact of technology on daily life (Selby \& Woollard,
2013). Early frameworks emphasized procedural thinking and programming (Papert, 1980/2020), while later\wrap{}
frameworks expanded to center concepts, practices, and perspectives (e.g., Brennan \& Resnick, 2012), and more
recently broadened to include social, cultural, and social justice dimensions (Kafai et al., 2016; Kafai et al., 2019).\wrap{}
As emerging technologies continue to redefine computation, the rise of quantum information science (QIS)
(Nielsen \& Chuang, 2010) calls for a new kind of computational literacy that goes beyond binary, deterministic
logic (Nita et al., 2023). QIS technologies, including computing, communication, and sensing, embody\wrap{}
fundamentally different principles for representing, processing, and reasoning about information, challenging
educators to articulate and cultivate Quantum Computational Thinking (QCT).

Recent calls to broaden participation in QIS education recommend introducing it early in the K–12
learning trajectory (Franklin et al., 2020) so as to avoid concentrating participation among a small elite and thereby
deepening existing inequities. Engaging students early demystifies quantum concepts and practices and enables\wrap{}
students to envision how quantum technologies might transform areas such as communication, security, or
medicine.

This paper examines what QCT might entail and why cultivating quantum literacy represents both an
educational opportunity and a democratic necessity. We trace the evolution of CT frameworks, explore why
quantum computing matters for learning and human development, examine core quantum concepts and their
cognitive demands, and return to foundational questions that were debated in early CT discourse.

\papersection{Computational thinking}
Nearly two decades ago, Wing (2006) introduced Computational Thinking (CT) as “a universally applicable
attitude and skill set everyone, not just computer scientists, would be eager to learn and use” (p. 33). Early work\wrap{}
by Papert (1980/2020) framed CT primarily in terms of procedural thinking and programming. Subsequent
scholars broadened its scope: Grover and Pea (2013) identified transferable competencies such as abstraction,
decomposition, and debugging; Brennan and Resnick (2012) reframed CT as the interplay of concepts, practices,
and perspectives, shifting attention toward epistemic and identity dimensions; and Kafai (2016) proposed
computational participation to foreground the social, cultural, and ethical aspects of computing.

Yet across these perspectives, CT remains grounded in classical, deterministic, binary logic. When these
frameworks were established, quantum technologies were largely theoretical (Nielsen \& Chuang, 2010). Today,
quantum information science (QIS) is rapidly transitioning from theory to application, promising transformative
impacts. The question is no longer whether quantum technologies will redefine the computational landscape, but\wrap{}
how soon and for whom. This shift calls for re-examining what it means to think computationally. Quantum
Computational Thinking (QCT) does not replace classical CT, but extends it to address a distinct class of problems
that quantum computation is uniquely suited to tackle. In the next section, we explore what QCT entails and how
quantum concepts, practices, and perspectives can deepen and extend CT for the emerging quantum era.

\originalpage

\papersection{Why quantum computing matters}
Quantum computing exploits the laws of quantum mechanics rather than those of classical physics, and is part of\wrap{}
a broader family of emerging quantum technologies, including computers, sensors, communication systems, and\wrap{}
cryptography (Nielsen \& Chuang, 2010). The potential applications are vast. To name just a few, these
technologies might accelerate material discovery for clean energy (Alexeev et al., 2024), optimize complex
systems across industries (Sciorilli et al., 2025), and simulate molecular interactions to advance drug development\wrap{}
(Santagati et al., 2024). Yet this same power poses serious risks, including the potential to break the predominant
encryption methods used to secure internet communications (Mosca, 2018).

Understanding quantum information science matters not only for physicists and computer scientists, but
for anyone concerned with technology’s role in society. From a learning and human development perspective,
quantum computing is a cultural tool that might mediate human activity and reshape practices across domains
(Vygotsky, 1978). As with writing, the printing press, the World Wide Web, and generative AI, successive\wrap{}
innovations in information and communication technologies have continually reorganized cognitive work,
redistributing intelligence across people, artifacts, and environments in ways that redefine which problems
become thinkable (Pea, 1993). Quantum technologies promise a similarly transformative horizon. But how do\wrap{}
quantum computers work, and what gives them their computational advantages?

\papersection{Quantum computing core concepts}
At their core, quantum computers can process information about all possible inputs simultaneously (Deutsch,
1985). When we read out an answer, however, the quantum computer outputs only one result, selected at \textit{random}
(Born, 1926; Deutsch, 1985). The key insight is that we can systematically reshape the probability distribution
before observation by manipulating how these parallel computations \textit{interfere} with each other, causing incorrect\wrap{}
answers to cancel out while the correct answer is amplified to emerge with high probability (Nielsen \& Chuang,
2010). The central challenge lies in determining when such algorithmic approaches are possible and designing the
procedures to implement them (Kerenidis \& Cherrat, 2025).

Three fundamental concepts underlie quantum computing and quantum information science more
broadly: \textit{superposition, measurement, and entanglement. Superposition} enables a \textit{qubit}, the quantum version of a\wrap{}
classical \textit{bit}, to exist as a combination of 0 and 1, rather than being restricted to either. This does not mean the
qubit is simultaneously 0 and 1 in the classical sense; rather, superposition represents a distinct quantum state that\wrap{}
combines properties of both. With multiple qubits in superposition, a quantum computer simultaneously
represents all possible combinations of 0s and 1s across all of those qubits, scaling exponentially: 100 qubits\wrap{}
represent roughly 10\raisebox{3.52bp}{\fontsize{6.48bp}{6.48bp}\selectfont 30} possible inputs at once. \textit{Measurement} forces a qubit from superposition into a definite
classical state, 0 or 1, and this irreversibility creates a critical constrain for algorithm design: We cannot observe
qubits without destroying their superposition, and we cannot duplicate quantum states (the no-cloning theorem)\wrap{}
(Scarani et al., 2005). \textit{Entanglement} correlates qubits such that the measurement outcome of one determines the\wrap{}
outcome of another in ways with no classical explanation (Bell, 1964; Horodecki et al., 2009). Crucially,
operations on one qubit alter the joint state shared between entangled qubits, enabling the manipulation of\wrap{}
nonclassical correlations that underlies quantum speedups (Jozsa \& Linden, 2003).

These three concepts differ from classical, deterministic intuitions about information and computation.
While classical computers can theoretically simulate quantum computers, doing so requires exponentially
increasing resources as problems scale (Xu et al., 2023). The goal of quantum computing is therefore not to
implement any algorithm on quantum hardware, but to identify algorithms that demonstrate quantum advantage\wrap{}
– that is, algorithms that outperform any known classical alternative (Preskill, 2018). Discovering such algorithms
is not merely a technical challenge; it demands entirely new computational intuitions with no classical equivalent
(Aaronson, 2013), and requires recognizing which problems are well-suited to quantum approaches. QCT, we
argue, is not simply a new technical skill set, but rather a fundamentally different approach to problem-solving.

\papersection[-0.48bp]{Exploring quantum computational thinking}
A useful starting point for investigating QCT is the computational thinking framework put forth by Brennan and
Resnick (2012). Their framework operates at three levels (\textit{concepts, practices, and perspectives}), capturing both\wrap{}
cognitive and social dimensions of computation\textit{.} \textit{Concepts} are the “[ideas] designers engage with as they
program,” \textit{practices} are what they “develop as they engage with the concepts,” and \textit{perspectives} are what the
“designers form about the world around them and themselves.” While these components remain essential in\wrap{}
quantum computing contexts, the distinctive quantum phenomena of superposition, measurement, and
entanglement introduce elements that extend beyond traditional CT frameworks.

\originalpage

As outlined above, at the conceptual level, quantum computing introduces \textit{randomness}, \textit{interference},
\textit{superposition}, \textit{entanglement}, and \textit{measurement}. These concepts enable distinctive computational practices. One
such practice is \textit{accepting probabilistic answers to gain efficiency}: Rather than requiring algorithms that produce
correct answers, we can design algorithms that output correct answers with high probability. The Schwartz-Zippel
algorithm for polynomial identity (zero) testing exemplifies this approach, where if we evaluate the polynomial
on enough inputs and they all evaluate to zero, then we can conclude with high likelihood that the polynomial is
identically zero (Schwartz, 1980). As long as an algorithm is more likely to output the correct answer than not,\wrap{}
\textit{multiple executions} yield correctness with confidence exceeding any desired threshold. This practice is not
exclusively quantum, as it requires only \textit{randomness}, which is widely believed (though not proven) to be
simulatable on classical computers (Impagliazzo \& Widgerson, 2001). Quantum computing applies this practice
through a distinctly quantum mechanism: \textit{amplitude amplification}. Rather than solely relying on randomness,\wrap{}
quantum algorithms leverage superposition and interference to systematically enhance the probabilities of correct
outcomes. When qubits exist in superpositions of all possible states, carefully designed sequences of operations
shape interference patterns to amplify states that correspond to correct answers while suppressing those that
correspond to incorrect ones. Grover’s search algorithm exemplifies this technique, achieving a quadratic speedup
over classical search methods (Grover, 1996).

At the perspective level, quantum computing cultivates several orientations that transform how learners
might view computing, knowledge, and participation. The first is understanding \textit{computing as a physical process}
– that is, recognizing that computation operates through fundamental laws of the universe (Deutsch, 1985).
Deutsch’s (1985) insight that we can “program using physics” marks a conceptual shift that suggests computation\wrap{}
is not purely abstract, but rather is materially embodied. Understanding this can help learners see computation as
part of the natural world, connecting coding to broader scientific reasoning about systems and energy. A second\wrap{}
perspective is recognizing that \textit{measurement affects systems}. In classical computing, actions like checking a
variable’s value or accessing files typically have a negligible impact on the system state. Quantum computing, on\wrap{}
the other hand, demands deliberate attention to what we measure and when, as measurement alters the
computational state. While the idea that observation influences outcomes is not unique to quantum systems –
people, for example, often behave differently when they know they are being observed (Mayo, 1933) – quantum\wrap{}
computing renders this effect unavoidable, and theorizes it as governed by physical law rather than social
dynamics. Another important perspective that quantum computing promotes is the ability to \textit{design under}
\textit{uncertainty}. A quantum mindset encourages comfort with uncertainty and incomplete information. Learners learn\wrap{}
to work productively with probability distributions, anticipate multiple potential outcomes, and design algorithms
or arguments that perform well under indeterminacy. This contrasts with classical computational determinism and\wrap{}
aligns with scientific reasoning under uncertainty. Extending Brennan and Resnick’s idea that perspectives\wrap{}
involve seeing oneself in relation to others and to the world, quantum computational thinking adds an appreciation
for epistemic humility (Medina, 2013; Potter, 2022; Srivastava, 2025)\textit{,} which demands recognizing that\wrap{}
uncertainty is intrinsic and is not a flaw in understanding. It also introduces a participatory perspective (Kafai \&\wrap{}
Proctor, 2022) that emphasizes seeing oneself as part of a sociotechnical system whose design and access are\wrap{}
shaped by power and policy. Learners who grasp that access confers influence can better understand the ethical
stakes of emerging quantum technologies. These perspectives offer value beyond quantum computing contexts,
extending to broader domains of problem solving and scientific thinking. Their broader applicability suggests that
quantum computing provides conceptual tools and practices that can mediate thinking and problem-solving in
contexts well beyond quantum technologies themselves.

Kafai (2016) introduces the idea of computational participation, reframing computational thinking
through a social lens that emphasizes the communal nature of sharing, modifying, and remixing code, rather than\wrap{}
focusing exclusively on individual cognitive processes. Given that quantum technologies are currently large,
expensive, and limited primarily to large corporations and research institutions, such participation remains heavily
constrained. Most work on quantum computation is conducted not on physical devices but through simulation and
theoretical analysis. Viewing quantum computational thinking through a social justice lens (Kafai et al., 2019),\wrap{}
and considering what quantum technologies allow, it becomes clear that whoever controls access to these devices
holds significant power. For example, if only a privileged few people get to leverage the perfect security of
quantum communications while post-quantum encryption is not yet widely implemented, those individuals could
potentially compromise others’ privacy by breaking conventional encryption with quantum computers. Similarly,
if quantum machine learning algorithms prove effective for financial applications (e.g., stock exchange), those
with access could exploit this advantage to accumulate wealth disproportionally. While these scenarios may or
may not materialize, they warrant serious consideration in discussions of quantum technologies and their societal
implications.

\originalpage

We do not claim to have comprehensively discussed \textit{all} relevant concepts, practices, and perspectives
for quantum computational thinking here. Identifying the full range of concepts, practices, and perspectives\wrap{}
requires empirical investigation of how quantum information scientists actually think, work, and reason. We offer
this framework as an invitation to pursue such research and to investigate how quantum technologies, as cultural\wrap{}
tools that mediate human activity, might reshape learning, reasoning, and participation in an evolving
technological landscape, while attending critically to questions of access, power, and justice as quantum\wrap{}
technologies become integrated into society.

\papersection[-0.48bp]{Open questions for the learning sciences community}
Quantum computational thinking raises many of the same questions that were once asked about classical
computational thinking. During the 2010 Workshop on Computational Thinking, participants debated whether
computational thinking should be taught to everyone, particularly in K-12 education (NRC, 2010). Some argued
that not everyone would need computational thinking in their everyday lives, much like people do not need to
know how their automatic transmissions work in their cars. Other workshop participants countered with rationales
spanning multiple levels: CT enables personal empowerment and potentially liberating career pathways, enhances
inquiry across disciplines, and is essential for succeeding in a technological society and maintaining economic
competitiveness (NRC, 2010, p. 4).

Many of these same rationales apply to QCT, including its potential to support disciplinary inquiry, open
new career pathways, and sustain competitiveness in emerging technologies. Yet the case for quantum literacy
also rests on broader considerations that quantum computing shares with other consequential technologies, from
writing to artificial intelligence. Crucially, when powerful computational capabilities become concentrated only
in well-resourced institutions, broader literacy becomes essential to ensure informed democratic participation in\wrap{}
technology design and governance (Castells, 2010). Questions about research priorities, aims of regulation,
security implications, and equity in access affect all members of society, yet risk being decided by only a few\wrap{}
technical elites without broader public understanding.

What distinguishes the quantum case, however, is the cognitive challenges it presents. Quantum
computational thinking demands reasoning that fundamentally contradicts classical intuitions about information,
causality, and computation. Unlike learning to use AI systems, which build mostly on familiar computational
concepts, quantum thinking requires developing entirely new intuitions. If these indeed represent genuinely novel
modes of reasoning, as we have argued, there are profound implications for when and how QCT should be taught.
Currently, most people first encounter quantum concepts in late undergraduate education, if at all (Nita et al.,
2023; Singh et al., 2022). Yet developing genuine quantum intuition, rather than surface familiarity, may require
extended engagement over time. This raises important questions about the curriculum learning activities needed:
Should quantum concepts be introduced earlier? If so, how can they best be made developmentally appropriate?
Our aim is not to provide definitive answers, but to open a dialogue about how the learning sciences community
might prepare learners for an increasingly quantum-mediated world.

\papersection{References}
\reference Alexeev, Y., Amsler, M., Barroca, M. A., Bassini, S., Battelle, T., Camps, D., ... \& Zubarev, D. (2024). Quantum-%
centric supercomputing for materials science: A perspective on challenges and future directions. \textit{Future}
\textit{Generation Computer Systems}, \textit{160}, 666-710.

\reference Aaronson, S. (2013). \textit{Quantum computing since Democritus}. Cambridge University Press.

\reference Bell, J. S. (1964). On the einstein podolsky rosen paradox. \textit{Physics Physique Fizika}, \textit{1}(3), 195.

\reference Brennan, K., \& Resnick, M. (2012, April). New frameworks for studying and assessing the development of\wrap{}
computational thinking. In \textit{Proceedings of the 2012 annual meeting of the American educational}\wrap{}
\textit{research association, Vancouver, Canada} (Vol. 1, p. 25).

\reference Born, Max (1926). \textquotedbl{}Zur Quantenmechanik der Stoßvorgänge\textquotedbl{} [On the quantum mechanics of collisions].
Zeitschrift für Physik. 37 (12): 863–867.

\reference Castells, M. (2010). \textit{End of millennium}. John Wiley \& Sons.

\reference Deutsch, D. (1985). Quantum theory, the Church–Turing principle and the universal quantum computer.
\textit{Proceedings of the Royal Society of London. A. Mathematical and Physical Sciences}, \textit{400}(1818), 97-%
117.).

\reference Franklin, D., Palmer, J., Landsberg, R., Marckwordt, J., Muller, A., Singhal, K., ... \& Harlow, D. (2020). Initial
learning trajectories for K-12 quantum computing. In Proceedings of the 51st ACM technical symposium
on computer science education (pp. 1331-1331).

\reference Grover, L. K. (1996). A fast quantum mechanical algorithm for database search (No. arXiv:quant-ph/9605043).
arXiv. \href{https://doi.org/10.48550/arXiv.quant-ph/9605043}{https://doi.org/10.48550/arXiv.quant-ph/9605043}

\originalpage

\reference Grover, S., \& Pea, R. (2013). Computational thinking in K–12: A review of the state of the field. \textit{Educational}
\textit{researcher}, \textit{42}(1), 38-43.

\reference Horodecki, R., Horodecki, P., Horodecki, M., \& Horodecki, K. (2009). Quantum entanglement. \textit{Reviews of}\wrap{}
\textit{modern physics}, \textit{81}(2), 865-942.

\indentedreference Impagliazzo, R., \& Wigderson, A. (2001). Randomness vs Time: Derandomization under a Uniform\wrap{}
Assumption. Journal of Computer and System Sciences, 63(4), 672–688.
\href{https://doi.org/10.1006/jcss.2001.1780}{https://doi.org/10.1006/jcss.2001.1780}

\reference Jozsa, R., \& Linden, N. (2003). On the role of entanglement in quantum-computational speed-up. \textit{Proceedings of}\wrap{}
\textit{the Royal Society of London. Series A: Mathematical, Physical and Engineering Sciences}, \textit{459}(2036),
2011-2032.

\reference Kafai, Y. B. (2016). From computational thinking to computational participation in K-12 education.
\textit{Communications of the ACM}, \textit{59}(8), 26-27. \href{https://doi.org/10.1145/2955114}{https://doi.org/10.1145/2955114}

\reference Kafai, Y. B., \& Proctor, C. (2022). A revaluation of computational thinking in K–12 education: Moving toward
computational literacies. \textit{Educational Researcher}, \textit{51}(2), 146-151.

\reference Kafai, Y. B., Proctor, C., \& Lui, D. A. (2019). Framing computational thinking for computational literacies in K-\wrap{}%
12 education. In \textit{Weizenbaum Conference} (p. 6). DEU.

\reference Kerenidis, I., \& Cherrat, E.-A. (2025). Quantum Agents for Algorithmic Discovery (No. arXiv:2510.08159).\wrap{}
arXiv. \href{https://doi.org/10.48550/arXiv.2510.08159}{https://doi.org/10.48550/arXiv.2510.08159}

\reference Mayo, E. (1933). The human problems of an industrial civilization. Macmillan Co.

\reference Medina, J. (2013). The epistemology of resistance: Gender and racial oppression, epistemic injustice, and resistant
imaginations. Oxford University Press.

\reference Mosca, M. (2018). Cybersecurity in an era with quantum computers: Will we be ready?. \textit{IEEE Security \& Privacy},
\textit{16}(5), 38-41.

\reference Nielsen, M. A., \& Chuang, I. L. (2010). \textit{Quantum Computation and Quantum Information: 10th Anniversary}
\textit{Edition}. Cambridge: Cambridge University Press.

\reference Nita, L., Mazzoli Smith, L., Chancellor, N., \& Cramman, H. (2023). The challenge and opportunities of quantum
literacy for future education and transdisciplinary problem-solving. \textit{Research in Science \& Technological}
\textit{Education}, \textit{41}(2), 564-580.

\reference National Research Council (NRC), Division on Engineering, Physical Sciences, Computer Science,
Telecommunications Board, \& Committee for the Workshops on Computational Thinking. (2010).
\textit{Report of a workshop on the scope and nature of computational thinking}. Washington, DC: National
Academies Press.

\reference Papert, S. A. (2020). \textit{Mindstorms: Children, computers, and powerful ideas}. Basic books.

\reference Pea, R. D. (1993). Practices of distributed intelligence and designs for education. \textit{Distributed cognitions:}
\textit{Psychological and educational considerations}, \textit{11}, 47-87.

\reference Potter, N. N. (2022). The virtue of epistemic humility. Philosophy, Psychiatry, \& Psychology, 29(2), 121-123.
\href{https://doi.org/10.1353/ppp.2022.0022}{https://doi.org/10.1353/ppp.2022.0022}

\reference Preskill, J. (2018). Quantum computing in the NISQ era and beyond. \textit{Quantum}, \textit{2}, 79.

\reference Santagati, R., Aspuru-Guzik, A., Babbush, R., Degroote, M., González, L., Kyoseva, E., ... \& Utschig-Utschig,\wrap{}
C. (2024). Drug design on quantum computers. Nature Physics, 20(4), 549-557.

\reference Scarani, V., Iblisdir, S., Gisin, N., \& Acín, A. (2005). Quantum cloning. \textit{Reviews of Modern Physics}, \textit{77}(4), 1225-%
1256.

\reference Selby, C., \& Woollard, J. (2013). Computational thinking: the developing definition. SIGCSE 2014, 5-8 March,
Atlanta GA.

\reference Sciorilli, M., Borges, L., Patti, T. L., García-Martín, D., Camilo, G., Anandkumar, A., \& Aolita, L. (2025).\wrap{}
Towards large-scale quantum optimization solvers with few qubits. \textit{Nature Communications}, \textit{16}(1), 476.

\reference Singh, C., Levy, A., \& Levy, J. (2022). Preparing precollege students for the second quantum revolution with core
concepts in quantum information science. The Physics Teacher, 60(8), 639-641.

\reference Schwartz, J. T. (1980). Fast Probabilistic Algorithms for Verification of Polynomial Identities. J. ACM, 27(4),
701–717. \href{https://doi.org/10.1145/322217.322225}{https://doi.org/10.1145/322217.322225}

\reference Srivastava, P. (2025). Why is epistemic humility provocative? A reflexive story. In Transforming Development\wrap{}
in Education (pp. 157-174). Edward Elgar Publishing. \href{https://doi.org/10.4337/9781035337798.00017}{https://doi.org/10.4337/9781035337798.00017}

\reference Vygotsky, L. S. (1978). Mind in society (M. Cole, V. John-Steiner, S. Scribner, \& E. Souberman, Eds.).

\reference Wing, J.M. (2006). Computational thinking. Communications of the ACM, 49(3), 33-35.

\reference Xu, X., Benjamin, S., Sun, J., Yuan, X., \& Zhang, P. (2023). A Herculean task: Classical simulation of quantum
computers (No. arXiv:2302.08880). arXiv. \href{https://doi.org/10.48550/arXiv.2302.08880}{https://doi.org/10.48550/arXiv.2302.08880}

\end{document}